\documentclass[12pt,journal,onecolumn,oneside]{IEEEtran}
\usepackage[T1]{fontenc}
\usepackage[margin=1in]{geometry}
\usepackage{amsmath,amssymb,microtype,cite}
\usepackage{booktabs,capt-of}
\usepackage[hidelinks]{hyperref}
\hypersetup{pdftitle={A Lower Bound on the Length of Binary Triorthogonal Codes via Classical Redundancy},pdfauthor={}}
\newcommand{\F}{\mathbb F_2}
\newcommand{\K}{\mathbb K}
\newcommand{\one}{\mathbf 1}
\newcommand{\T}{\mathsf T}
\newcommand{\pair}{\mathcal B}
\DeclareMathOperator{\wt}{wt}
\DeclareMathOperator{\rk}{rank}
\DeclareMathOperator{\row}{row}
\DeclareMathOperator{\Span}{span}
\DeclareMathOperator{\diag}{diag}
\newtheorem{theorem}{Theorem}
\newtheorem{proposition}{Proposition}
\newcommand*{\AuthorName}{}
\newcommand*{\InstitutionName}{}
\newcommand*{\EmailAddress}{}

\newcommand*{\AuthorField}[2]{%
  \ifx#1\empty
    \strut #2%
  \else
    #1%
  \fi}
\title{\LARGE A Lower Bound on the Length of\\Binary Triorthogonal Codes via Classical Redundancy}
\author{%
  \AuthorField{\AuthorName}{Peifeng Lin}\\[0.45em]
  \normalfont\normalsize
  \AuthorField{\InstitutionName}{Lomonosov Moscow State University}\\[0.35em]
  \AuthorField{\EmailAddress}{plin@cs.msu.ru}}

\begin{document}
\pagestyle{plain}
\raggedbottom
\maketitle
\thispagestyle{plain}

\begin{abstract}
Let $r=r_2(k,d)$ denote the minimum redundancy of a binary linear
code of dimension $k$ and minimum distance at least $d$.
We prove that a binary triorthogonal code with $k\ge 1$ logical
qubits and $Z$-distance $d_Z\ge 2$ has length at least
$3k+3r+d_Z+((r+d_Z)\bmod 2)$, where $d=d_Z$.
Let $U$ be the row space of the triorthogonal matrix and $E$
the space spanned by its $h$ independent $X$ checks.
Li's bound $n\ge 3k+2h+2\rho$ involves the rank $\rho$ of a
rational pairing on $E\times(E*U)$, where $*$ denotes the Schur
product. We extend the second argument to the full dual $U^\perp$.
Since $E*U\subseteq U^\perp$, the extended pairing has rank
$\sigma\ge\rho$. A dimension count using both kernels of the
extended pairing yields $n\ge 3k+2h+2\sigma$.
By constructing two classical binary linear codes, we obtain
$h\ge r+1$ and $\sigma\ge\lceil(r+d_Z-2)/2\rceil$ in terms of
the minimum redundancy $r$. Substitution gives the
stated length bound in terms of $k$ and $d_Z$ alone.
\end{abstract}


\section{Introduction}
Bravyi and Haah~\cite[Secs.~IV and V]{bh} introduced binary
triorthogonal codes for magic state distillation. The parity
conditions on pairwise and triple row overlaps ensure that
$T^{\otimes n}$ followed by a diagonal Clifford correction implements
a logical $T$ gate on each of the $k$ encoded qubits. In the associated
distillation protocol, each block consumes $n$ noisy $T$ states and
produces $k$ output states conditional on a trivial $X$ syndrome.
The $Z$-distance $d_Z$ is the minimum weight of an input $Z$ error
that has trivial syndrome and induces a nontrivial logical error.

Nezami and Haah~\cite{nh} classified triorthogonal codes with
$n+k\le 38$ via low-weight Reed--Muller codewords. In the
asymptotic regime, San-Jos\'e~\cite{sj} used algebraic geometry
codes to construct families of binary triorthogonal codes with
positive asymptotic rate and positive relative distance.
For a prescribed number $k$ of logical qubits and a target
$Z$-distance $d_Z$, we derive a lower bound on the required
block length $n$.

The minimum length of a binary triorthogonal distillation code
with $k\ge 1$ and $d_Z\ge 2$ is $n=14$. Campbell and
Howard~\cite[Sec.~5]{ch} proved the lower bound, which is attained
by the Bravyi--Haah $[[14,2,2]]$ code~\cite[Sec.~VII]{bh}.
The corresponding $14$-to-$2$ protocol detects every input $Z$
error of weight one. Under ideal Clifford operations and independent
input $Z$ errors of probability $p$, the error probability of each
output conditioned on acceptance is $7p^2+O(p^3)$.

For fixed $k$ and distance threshold $d_Z\ge 2$, Nezami and
Haah~\cite[Lemma~7]{nh} proved $n\ge 2k$.
Li~\cite[Th.~1]{liA} determined the exact minimum length
$6\lceil k/2\rceil+8$ under this threshold. For every positive
even $k$, this minimum coincides with the length $3k+8$ of the
Bravyi--Haah construction~\cite[Eq.~(25)]{bh}.

The threshold $d_Z\ge 2$ alone does not quantify the additional
length required at higher distances. Prakash's transversal
Singleton bound~\cite[Sec.~2.3 and Th.~3.4]{pr}
specializes to $n\ge 2k+3d_Z-4$ for binary triorthogonal codes
with $d_Z\ge 2$. For $d_Z\ge 3$, Li~\cite[Sec.~4, p.~4]{liB}
proved $n\ge 3k+2d_Z+6$.

Our bound incorporates the minimum redundancy of a classical
binary linear code. Let $r_2(k,d)$ denote the least integer
$s\ge 0$ for which there exists a binary linear code of length
$k+s$, dimension $k$, and minimum Hamming distance at least $d$.

Table~\ref{tab:length-bounds} compares length bounds for $k\ge 1$.
Here $h$ is the number of independent $X$ checks, $r=r_2(k,d_Z)$,
and $\epsilon=(r+d_Z)\bmod 2$.

\medskip
\noindent\begin{minipage}{\linewidth}
\captionof{table}{Length bounds for binary triorthogonal codes}
\label{tab:length-bounds}
\small
\setlength{\tabcolsep}{3pt}
\renewcommand{\arraystretch}{1.17}
\begin{tabular*}{\linewidth}{@{\extracolsep{\fill}}lcl@{}}
\toprule
Source & Range & Lower bound on $n$ \\
\midrule
Campbell--Howard~\cite[Sec.~5]{ch}
  & $d_Z\ge 2$ & $14$ \\
Nezami--Haah~\cite[Lemma~7]{nh}
  & $d_Z\ge 2$ & $2k$ \\
Prakash~\cite[Th.~3.4]{pr}
  & $d_Z\ge 2$ & $2k+3d_Z-4$ \\
Li~\cite[Th.~1]{liA}
  & $d_Z\ge 2$ & $6\lceil k/2\rceil+8$ \\
Li~\cite[Sec.~4]{liB}
  & $d_Z\ge 3$ & $3k+2d_Z+6$ \\
Li~\cite[Lemma~2]{liA}
  & $d_Z\ge 2$ & $3k+2h+2\rho$ \\
\midrule
This work, Prop.~\ref{prop:length}
  & $d_Z\ge 2$ & $3k+2h+2\sigma\quad(\sigma\ge\rho)$ \\
This work, Th.~\ref{thm:main}
  & $d_Z\ge 2$ & $3k+3r+d_Z+\epsilon$ \\
\bottomrule
\end{tabular*}
\end{minipage}
\par\medskip

\begin{theorem}\label{thm:main}
For a binary triorthogonal matrix of length $n$ with $k\ge 1$
odd rows and $d_Z\ge 2$, put $r=r_2(k,d_Z)$. Then
\begin{equation}\label{eq:main}
 n\ge 3k+3r+d_Z+\bigl((r+d_Z)\bmod 2\bigr).
\end{equation}
\end{theorem}

The right-hand side of~\eqref{eq:main} is increasing in the
integer $r$. Thus any integer lower bound on $r$ yields a valid
length bound. Puncturing $d_Z-1$ coordinates of a code of minimum
distance at least $d_Z$ preserves its dimension, so $r\ge d_Z-1$.
Substitution in~\eqref{eq:main} yields a strict improvement over
$3k+2d_Z+6$ for $d_Z\ge 5$. For $d_Z=2$, a single parity check
suffices and $r=1$. In this case~\eqref{eq:main} reduces to
$n\ge 3k+6$, which for $k=2$ falls two qubits short of the
exact minimum of 14.

Proposition~\ref{prop:length} bounds $n$ in terms of the number
of independent $X$ checks and the rank of a bilinear pairing.
Propositions~\ref{prop:h} and~\ref{prop:sigma} derive lower bounds
on these two quantities by applying a common classical code
construction to two different sets of coordinates.

\section{The two ranks in the length bound}
\subsection{Checks and logical responses}
A binary matrix is \emph{triorthogonal} if the common
support of any two distinct rows and of any three distinct
rows has even cardinality~\cite{bh}. After restricting the even-weight
rows to a basis of their span and permuting the rows, we obtain
\[
 G=\begin{bmatrix}B\\L\end{bmatrix},\qquad
 B\in\F^{h\times n},\qquad L\in\F^{k\times n},
\]
where the $h$ rows of $B$ are independent and $L$ consists of the
$k$ odd-weight rows. We identify rows with vectors in the ambient
space and use column vectors for linear maps. Let $E=\row B$
and $U=\row G$. Pairwise orthogonality and the row parities give
\[
 BB^\T=0,\qquad BL^\T=0,\qquad LL^\T=I_k.
\]
Thus $U=E\oplus\row L$, $\dim U=h+k$, and
$U\cap U^\perp=E$. The Schur product $u*v$ of two vectors is
their coordinatewise product. For two subspaces, the Schur
product is the span of all such products. Triorthogonality implies
\begin{equation}\label{eq:star}
 E*U\subseteq U^\perp .
\end{equation}
By trilinearity it suffices to evaluate $\langle e*u,v\rangle$
on rows of $G$ with $e$ a row of $B$. For three distinct rows,
the inner product vanishes by triorthogonality. Repeated rows
reduce the expression to a pairwise inner product or the parity
of $\wt(e)$, both of which vanish.

The associated Calderbank--Shor--Steane (CSS)
code~\cite{cs,steane} has $X$-check
space $E$ and $Z$-check space $U^\perp$. For $z\in\F^n$,
$Bz$ is the syndrome of a $Z$ error. On $\ker B=E^\perp$,
the map $z\mapsto Lz$ gives its logical response and has
kernel $U^\perp$. Hence~\cite[Eq.~(11)]{nh}
\begin{equation}\label{eq:distance}
 d_Z=\min\{\wt(z): Bz=0,\ Lz\ne 0\}.
\end{equation}
No nondegeneracy assumption is required.

Write $a_i$ for column $i$ of $B$. If $a_i=0$, column $i$
of $L$ vanishes by~\eqref{eq:distance} since $d_Z\ge 2$.
Deleting these positions preserves $k$, $h$, and $d_Z$.
Any lower bound on the reduced length also holds for the
original length. Henceforth $n$ denotes the reduced length,
with $a_i\ne 0$ for all $i$ and $h\ge 1$.

\subsection{The global pairing}
Over $\K=\F(x_1,\ldots,x_h)$ let $x=(x_1,\ldots,x_h)^\T$
and $D=\diag(B^\T x)$. All diagonal entries
$a_i^\T x$ are nonzero. With subscripts denoting scalar extension,
define the global pairing and its rank by
\begin{equation}\label{eq:pair}
\begin{aligned}
 \pair &: E_{\K}\times (U^\perp)_{\K}\longrightarrow\K,\\
 \pair(e,y)&=\langle D^{-1}e,y\rangle,\qquad
 \sigma=\rk_{\K}\pair .
\end{aligned}
\end{equation}
Changing the basis of $E$ induces an invertible linear
substitution in $x$ and therefore preserves $\sigma$. Retaining
the zero columns of $G$ with $D_{ii}=1$ at those positions also
preserves $\sigma$, since their contribution to the pairing vanishes.

Li~\cite[Lemma~2]{liA} proved $n\ge 3k+2h+2\rho$, where $\rho$
is the rank of the restriction of~\eqref{eq:pair} to
$E_{\K}\times(E*U)_{\K}$. The inclusion~\eqref{eq:star} gives
$\sigma\ge\rho$. Extending Li's dimension argument to both kernels
of the global pairing yields the following bound.

\begin{proposition}\label{prop:length}
The length satisfies
\begin{equation}\label{eq:length}
 n\ge 3k+2h+2\sigma .
\end{equation}
\end{proposition}
\begin{IEEEproof}
All spaces in this proof are extended to $\K$, and we omit the
subscript denoting scalar extension. The coordinatewise
square of $B^\T x$ is $B^\T(x_1^2,\ldots,x_h^2)^\T$.
Thus $DU+D^2U\subseteq E*U\subseteq U^\perp$.
The left kernel of $\pair$ consists of the $e\in E$ with
$D^{-1}e\in (U^\perp)^\perp=U$. Since $DU\subseteq U^\perp$,
\[
 U\cap DU=E\cap DU=\ker_{\rm left}\pair .
\]
Its dimension is $h-\sigma$. Multiplying the intersection
by $D$ gives $DU\cap D^2U$, whence
\[
 \dim(DU+D^2U)=2(h+k)-(h-\sigma)=h+2k+\sigma .
\]
For all $e\in E$ and $u\in U$,
\[
 \pair(e,Du)=\langle e,u\rangle=0,\qquad
 \pair(e,D^2u)=\langle e,Du\rangle=0 .
\]
Consequently, $DU+D^2U$ lies in the right kernel of $\pair$,
whose dimension is $n-h-k-\sigma$. The resulting inequality
$h+2k+\sigma\le n-h-k-\sigma$ gives~\eqref{eq:length}.
\end{IEEEproof}

\section{Bounding $h$ via Redundancy }
We return to $\F$ and write $r=r_2(k,d_Z)$. A set of coordinates
that supports every logical response with zero syndrome determines
a classical code of dimension $k$ and minimum distance at least
$d_Z$. The redundancy of this code equals the rank of the checks
restricted to the chosen coordinates.

For $A\subseteq[n]=\{1,\ldots,n\}$, write $B_A,L_A,G_A$
for column restrictions and put $b(A)=\rk B_A$.
Suppose that a binary $|A|\times k$ matrix $Z_A$ satisfies
\begin{equation}\label{eq:section}
 B_A Z_A=0,\qquad L_A Z_A=I_k .
\end{equation}
For each nonzero message $m\in\F^k$, the extension of $Z_A m$
by zeros outside $A$ has syndrome zero and logical response $m$.
Its weight is therefore at least $d_Z$ by~\eqref{eq:distance}.

\emph{Reduction to length $k+b(A)$.}
By~\eqref{eq:section}, the image of $G_A$ contains
$\{0\}\times\F^k$. The projection of this image onto the syndrome
coordinates has rank $b(A)$ and kernel $\{0\}\times\F^k$.
The rank--nullity theorem gives $\rk G_A=b(A)+k$.
Let $J\subseteq A$ index a basis of the column space of $G_A$.
Since $G_J$ and $G_A$ have the same image, $\rk B_J=b(A)$.
Column independence ensures that each $\binom{0}{m}$ has a
unique preimage under $G_J$. As $m$ ranges over $\F^k$, these
preimages form the binary linear code
\[
 \ker B_J\quad\text{of parameters}\quad
 [k+b(A),\,k,\,\ge d_Z].
\]
Indeed, $L_J$ maps this kernel isomorphically onto $\F^k$,
so every nonzero word has nonzero logical response after
extension by zeros. It follows that
\begin{equation}\label{eq:extract}
 \text{\eqref{eq:section} holds on }A
 \quad\Longrightarrow\quad r_2(k,d_Z)\le b(A).
\end{equation}
The choice of a column basis preserves the image of $G_A$ and
thus provides a representative of each response supported on
$J$. Direct puncturing of $Z_A m$ outside $J$ need not preserve
its syndrome or its logical response.

For $A=[n]$, the choice $Z_A=L^\T$ satisfies~\eqref{eq:section}
and gives $r\le h$. This is the dual construction in the proof
of Sarvepalli and Klappenecker~\cite[Lemma~1]{sk}, with the
one-sided distance $d_Z$ retained. Triorthogonality permits
the removal of the support of a nonzero check while preserving
all logical responses, reducing the check rank by at least one.

\begin{proposition}\label{prop:h}
The number of independent $X$ checks satisfies
\begin{equation}\label{eq:h}
 h\ge r_2(k,d_Z)+1 .
\end{equation}
\end{proposition}
\begin{IEEEproof}
Choose $0\ne e\in E$ and let $A=\{i:e_i=0\}$.
By~\eqref{eq:star}, $G\diag(e)L^\T=0$. Thus the discarded
coordinates contribute zero to $GL^\T$, giving
\[
 B_A L_A^\T=0,\qquad L_A L_A^\T=I_k.
\]
Thus $Z_A=L_A^\T$ satisfies~\eqref{eq:section}. The nontrivial
linear combination of checks defining $e$ vanishes on $A$, so
$b(A)\le h-1$. Equation~\eqref{eq:extract} yields $r\le h-1$.
\end{IEEEproof}

For $d_Z\ge 3$, Li~\cite[Sec.~4, p.~4]{liB} obtained
$h\ge d_Z+1$. At $k=1$, the repetition code gives $r=d_Z-1$,
so Li's bound exceeds~\eqref{eq:h} by one.

\section{From the global rank to redundancy}
\begin{proposition}\label{prop:sigma}
The rank of the pairing in~\eqref{eq:pair} satisfies
\begin{equation}\label{eq:sigma}
 \sigma\ge\left\lceil\frac{r_2(k,d_Z)+d_Z-2}{2}\right\rceil .
\end{equation}
\end{proposition}

\begin{IEEEproof}
By~\eqref{eq:extract}, it suffices to construct a set $A$ satisfying
\eqref{eq:section} with $b(A)\le 2\sigma-d_Z+2$. We select
$t\le\sigma$ independent columns of $B$, called pivots.
Errors supported on the pivot positions can cancel any syndrome
in their span. The distance constraint then limits the number of
additional syndrome classes needed to realize all logical responses
to at most $t-d_Z+2$.

\emph{Step 1. Pivot selection and rank reduction.}
The column $a_i$ is the syndrome of a unit error at position $i$.
For $j$ pivots at positions $s_1,\ldots,s_j$, define
\[
 V_j=\Span\{a_{s_1},\ldots,a_{s_j}\},\qquad
 Q_j=\F^h/V_j .
\]
The cosets of $V_j$ partition the positions into classes
\[
 I_\alpha^{(j)}=\{i:a_i+V_j=\alpha\},\qquad \alpha\in Q_j .
\]
Two positions in the same class have syndromes differing
by a linear combination of the chosen pivots. Let $\one_T$ denote
the indicator vector of $T\subseteq[n]$. The initial pivot space
and test space are $V_0=0$ and $Y_0=U^\perp$, respectively.

Suppose that $\langle y,\one_{I_\alpha^{(j)}}\rangle=1$ for
some $\alpha\ne 0$ in $Q_j$ and some $y\in Y_j$.
For any such $\alpha$, let $T_{j+1}=I_\alpha^{(j)}$,
choose $s_{j+1}\in T_{j+1}$, and define
\[
 V_{j+1}=V_j+\Span\{a_{s_{j+1}}\},\qquad
 Y_{j+1}=Y_j\cap\one_{T_{j+1}}^\perp .
\]
Here $\one_T^\perp$ is the space of vectors of even parity on $T$.
Since $\alpha\ne 0$, the new pivot increases the dimension of the
pivot space by one. Every position in $T_{j+1}$ belongs to the
zero class at all subsequent stages. The procedure terminates
after $t\le h$ steps when no such pair $(\alpha,y)$ exists.

To prove $t\le\sigma$, fix coordinates on $Q_j$ and let the rows
of $H_j$ form a basis of $Y_j$. For a column $\xi$ of $h-j$
indeterminates, define the rational matrix
\begin{equation}\label{eq:pivot}
 M_j(\xi)=
 \sum_{\alpha\in Q_j\setminus\{0\}}
 \frac{\alpha\bigl(H_j\one_{I_\alpha^{(j)}}\bigr)^\T}
      {\alpha^\T\xi}.
\end{equation}
The rank of $M_j$ is taken over the rational function field
in the remaining variables, with the empty matrix assigned rank
zero. Grouping equal labels in $BD^{-1}H_0^\T$ gives $M_0(x)$
in the original coordinates, so $\rk M_0=\sigma$. A change of
basis in $Q_j$ induces an invertible row transformation and an
invertible substitution of variables. A change of basis in $Y_j$
induces an invertible column transformation.

For $j<t$, choose coordinates in which the selected label is
the first unit vector. Choose the first row of $H_j$ to have
odd parity on $T_{j+1}$ and the remaining rows to form a
basis of $Y_{j+1}$. The selected
term in~\eqref{eq:pivot} has a single nonzero entry
$1/\xi_1$ in position $(1,1)$. Every other denominator
remains a nonzero linear form when $\xi_1=0$, since over
$\F$ the only nonzero multiple of the first unit vector
is itself. Multiplication of the first row by $\xi_1$ followed
by specialization at $\xi_1=0$ yields
\[
 \begin{bmatrix}
   1&0\\ *& M_{j+1}(\xi_2,\ldots,\xi_{h-j})
 \end{bmatrix}.
\]
Deleting the first coordinate projects the labels to $Q_{j+1}$.
After specialization, terms with the same nonzero projection
have a common denominator, and their indicator vectors sum to
the indicator of the merged class. The remaining columns
correspond to the chosen basis of $Y_{j+1}$. Every minor that
is nonzero after specialization is nonzero over the original
function field. Since the row scaling preserves rank over that
field, $\rk M_j\ge 1+\rk M_{j+1}$. Iteration gives $t\le\sigma$.

\emph{Step 2. Orthogonality for nonzero residual syndromes.}
Put $S=\{s_1,\ldots,s_t\}$, $V=V_t$, and
$I_\alpha=I_\alpha^{(t)}$. For each $\alpha\ne 0$ in $Q_t$,
the indicator $\one_{I_\alpha}$ is orthogonal to $Y_t$.
Taking orthogonal complements in the definition of $Y_t$
gives
\begin{equation}\label{eq:stop}
 \one_{I_\alpha}=u_\alpha+
 \sum_{j=1}^t\lambda_{\alpha j}\one_{T_j},
 \qquad u_\alpha\in U,\quad \lambda_{\alpha j}\in\F .
\end{equation}
The inclusion $u_\alpha\in U$ follows from $Y_0^\perp=U$.
To eliminate the sum in~\eqref{eq:stop}, let $\ell$ be a linear
functional on $Q_t$ with $\ell(\alpha)=1$. The vector $e$ defined
by $e_i=\ell(a_i+V)$ belongs to $E$, equals one on $I_\alpha$,
and vanishes on $I_0$. Since $T_j\subseteq I_0$ for every $j$,
taking the Schur product of~\eqref{eq:stop} with $e$ yields
\begin{equation}\label{eq:ind}
 \one_{I_\alpha}=e*u_\alpha\in U^\perp
 \qquad(\alpha\ne 0).
\end{equation}

\emph{Step 3. Logical representatives vanishing on the pivots.}
Since $B_S$ has independent columns, choose a binary matrix
$R$ with $RB_S=L_S$ and put $X=L+RB$. Then
\begin{equation}\label{eq:clean}
 X_S=0,\qquad XX^\T=I_k,\quad
 Xz=Lz\ \ (Bz=0).
\end{equation}
The Gram identity follows from $BB^\T=BL^\T=0$ and
$LL^\T=I_k$. Let $\beta_i$ be column $i$ of $X$.
For $i\in T_j$, the inclusion $a_i\in V_j$ implies the existence
of an error supported on the first $j$ pivot positions with
syndrome $a_i$. Adding this error to the unit error at $i$
gives a vector $z$ with $Bz=0$ and $\wt(z)\le j+1$.
Since $X_S=0$, its logical response is $Lz=Xz=\beta_i$.
For $j\le d_Z-2$, the weight of $z$ is strictly less than $d_Z$,
so~\eqref{eq:distance} implies
\begin{equation}\label{eq:early}
 X_{T_j}=0\quad\text{for }j\le d_Z-2 .
\end{equation}
The same argument with all $t$ pivots gives $X_{I_0}=0$
if $t\le d_Z-2$.

\emph{Step 4. Selection of classes preserving the Gram matrix.}
To construct a union $A$ of classes satisfying $X_A X_A^\T=I_k$,
we decompose $XX^\T$ into the contributions
\[
 P_\alpha=X_{I_\alpha}X_{I_\alpha}^\T
          =\sum_{i\in I_\alpha}\beta_i\beta_i^\T .
\]
Their sum is $I_k$. For $\alpha\ne 0$ the diagonal of
$P_\alpha$ is $X\one_{I_\alpha}=0$ by~\eqref{eq:ind} and
binary squaring. Therefore the diagonal comes entirely
from $P_0$. In particular $t\ge d_Z-1$, since otherwise
$X_{I_0}=0$ would contradict $k\ge 1$.

To control the off-diagonal entries, let $F(v)$ be
$X\diag(v)X^\T$ with its diagonal set to zero. This linear
map vanishes on $U$. Indeed, the product of two distinct
rows of $L$ is orthogonal to $U$ by pair and triple
orthogonality. Replacing either row by its sum with a check
preserves this property by~\eqref{eq:star}. Consequently
$F(\one_{I_\alpha})=P_\alpha$ for $\alpha\ne 0$, and
applying $F$ to~\eqref{eq:stop} gives, by~\eqref{eq:early},
\[
 P_\alpha=\sum_{j=d_Z-1}^{t}
             \lambda_{\alpha j}F(\one_{T_j})\qquad(\alpha\ne 0).
\]
The matrices $P_\alpha$ with $\alpha\ne 0$ therefore span a space
of dimension at most $t-d_Z+2$. Expressing $\sum_{\alpha\ne 0}P_\alpha$
in a basis selected from these matrices gives coefficients in $\F$.
The labels with coefficient one form a set $\mathcal J$ satisfying
\begin{equation}\label{eq:gram}
 |\mathcal J|\le t-d_Z+2,\qquad
 P_0+\sum_{\alpha\in\mathcal J}P_\alpha=I_k .
\end{equation}

\emph{Step 5. Syndrome cancellation and code extraction.}
Let $A=I_0\cup\bigcup_{\alpha\in\mathcal J} I_\alpha$.
By~\eqref{eq:gram}, $X_A^\T$ is a right inverse of $X_A$.
We construct a right inverse $Z_A$ with columns in $\ker B_A$
by adding a correction supported on the pivot positions.
Applying the quotient map $\pi:\F^h\to Q_t$ columnwise gives
\[
 \pi(B_A X_A^\T)=
 \sum_{\alpha\in\mathcal J}\alpha(X\one_{I_\alpha})^\T=0
\]
by~\eqref{eq:ind}. Hence each syndrome lies in
$V=\Span\{a_s:s\in S\}$. As $S\subseteq I_0$, there is an
$|A|\times k$ matrix $W$ supported on the rows indexed by
$S$ such that $B_A W=B_A X_A^\T$. Set
\[
 Z_A=X_A^\T+W .
\]
Then $B_A Z_A=0$, and $X_S=0$ yields
\[
 L_A Z_A=X_A Z_A=X_A X_A^\T+X_AW=I_k .
\]
Thus~\eqref{eq:section} holds. Modulo $V$ the columns of
$B_A$ have at most $|\mathcal J|$ distinct nonzero labels.
Applying~\eqref{eq:extract} and~\eqref{eq:gram} gives
\[
 r\le b(A)\le t+|\mathcal J|\le 2t-d_Z+2\le 2\sigma-d_Z+2 .
\]
Rearranging and using integrality proves~\eqref{eq:sigma}.
\end{IEEEproof}

\section{Proof of Theorem~\ref{thm:main}}
\begin{IEEEproof}
Proposition~\ref{prop:h} gives $2h\ge 2r+2$.
By Proposition~\ref{prop:sigma}, $2\sigma$ is even and at
least $r+d_Z-2$.
Thus, writing $\epsilon=(r+d_Z)\bmod 2$, we obtain from
Proposition~\ref{prop:length}
\begin{align*}
 n&\ge 3k+2h+2\sigma\\
  &\ge 3k+(2r+2)+(r+d_Z-2+\epsilon)\\
  &=3k+3r+d_Z+\epsilon .\tag*{\IEEEQEDhere}
\end{align*}
\end{IEEEproof}

\end{document}